\documentclass[12pt]{article}   

\usepackage{setspace}         
\usepackage{placeins}
\usepackage{graphicx}           
\usepackage{amsmath}
\usepackage{xcolor}
\usepackage[authoryear]{natbib}
\usepackage[utf8]{inputenc}
\usepackage{amsmath, amssymb}
\usepackage{amsthm}
\usepackage{bm}
\usepackage{authblk}
\usepackage[letterpaper, margin=1in]{geometry}
\usepackage{enumitem}
\usepackage{xcolor}
\usepackage{hyperref}
\usepackage{amsmath,amsfonts}
\usepackage{soul}
\usepackage[authoryear]{natbib}
\usepackage{enumitem}

\newtheorem{theorem}{Theorem}
\newtheorem{assumption}{Assumption}
\newtheorem{proposition}{Proposition}

\numberwithin{intassumption}{assumption}

\newcommand{\eqdef}{\stackrel{\text{def}}{=}}
\newcommand{\E}{\mathbb{E}}
\newcommand{\indep}{\perp \!\!\! \perp}
\newcommand{\bX}{\bm X}

\hypersetup{colorlinks=true,linkcolor=blue,filecolor=blue,citecolor=blue}

\date{}
\title{Adaptive Data Fusion with Misaligned Outcomes Using Control Variates}

\author[1]{Nannan Wang}
\author[1,2]{Kevin Josey}
\author[2]{David Bekelman}
\author[3]{Keith Barnatchez}

\affil[1]{\small Department of Biostatistics \& Informatics, Colorado School of Public Health, Aurora, CO}
\affil[2]{US Department of Veterans Affairs Eastern Colorado Healthcare System, Aurora, CO}
\affil[3]{Department of Biostatistics, Johns Hopkins Bloomberg School of Public Health, Baltimore, MD}

\begin{document}\emergencystretch=1em

\maketitle

\begin{abstract}
\setstretch{1}

\noindent Combining information across studies is a common approach for improving the efficiency of causal effect estimates, yet this approach is challenged when the primary outcome of interest is only observed in one study. We call this outcome misalignment: the primary outcome is only measured in the target study, while an auxiliary study collects the same covariates and secondary outcomes. In this paper, we show that despite this misalignment, shared secondary outcomes can be used to improve precision for the treatment effect  on the target study’s primary outcome. To enable these gains while limiting bias from violations of transportability, we propose a data-adaptive control variate estimator. Our method augments an initial estimator of the target study’s primary outcome average treatment effect with the difference between secondary outcome treatment effect estimates obtained in the target study and transported from the source study. We select the penalty by cross-validation. We establish that under a rate-scaled penalty and regularity conditions, the resulting estimator is consistent and asymptotically normal at each fixed discrepancy, achieving variance reduction when the discrepancy is zero and the control variate is informative, while reverting to the target-study-only estimator when the discrepancy is nonzero. We evaluate the cross-validated procedure through simulation studies and estimate the effect of collaborative palliative care on quality of life in adults with cardiopulmonary illnesses using the ADAPT and CASA randomized trials.
\end{abstract}

\section{Introduction}

Combining information across studies, a practice often referred to as \textit{data fusion}, is an increasingly common strategy for drawing reliable causal inferences \citep{colnet2024causal}. However, data fusion methods require caution, because systematic differences between studies can introduce bias when they are left unaccounted for \citep{Degtiar2023}. One key challenge in data fusion occurs when the primary outcome of interest is measured in one study but is missing entirely in another, even when the two studies share valuable secondary information. We refer to this problem as \textit{outcome misalignment}. For example, in a randomized trial of web-based cognitive behavioral therapy for depression, depressive symptoms measured by the Beck Depression Inventory-II (BDI-II) served as the primary outcome, while anxiety measured by the Hospital Anxiety and Depression Scale Anxiety subscale (HADS-A) and health-related quality of life measured by the EuroQol visual analog scale (EQ-5D VAS) were collected as secondary outcomes \citep{hoifodt2013clinical}. A separate randomized depression trial did not measure the BDI-II, but collected the same HADS-A and EQ-5D VAS measures as secondary outcomes \citep{kenter2016effectiveness}. In this setting, the auxiliary study does not contain the target study's primary outcome, but the shared secondary outcomes provide overlapping information that may still be leveraged to improve estimation in the target study.

Many existing data fusion methods consider settings where the primary outcome in the target study is observed in all auxiliary studies \citep{colnet2024causal}. In these settings, one option is to avoid data fusion entirely and  only analyze data from the target study, for example using augmented inverse probability weighting (AIPW) 
\citep{Robins1994Estimation,Bang2005DoublyRobust}.  This strategy avoids the risk of incurring bias from external data, but may be inefficient since it ignores information in the auxiliary study. When the primary outcome is instead only observed in the auxiliary study, approaches from the generalizability and transportability literature provide methods that enable estimates to be transported to the target study. This literature includes methods which construct doubly-robust transportation estimators \citep{rudolph2017robust,dahabreh2019generalizing,Dahabreh2020Extending}, with more recent work accommodating settings where the source and target studies measure different sets of covariates \citep{han2023multiply,Zeng2024Efficient}. Across these settings, transporting treatment effects across studies typically requires exchangeability of the potential outcome distribution across sources after conditioning on baseline covariates \citep{Degtiar2023}, or additionally post-treatment mediators \citep{rudolph2022efficiently}.

A separate line of work, typically focused on single-source studies, leverages secondary outcomes to improve efficiency of treatment effect estimates on a partially missing primary outcome. The semi-supervised learning and surrogate outcome literatures construct estimators that leverage secondary outcomes to improve efficiency \citep{kallus2024role,hou2025efficient}. More recent work has begun to directly consider multi-study outcome misalignment. \cite{duong2023sensitivity} developed sensitivity analyses for violations to an assumption that the primary study potential outcome distribution is transportable across studies given baseline covariates and post-treatment secondary outcomes.   Most closely related to our work, \cite{parikh2025cautionary} considered multi-source outcome misalignment problems where no primary or auxiliary outcomes are commonly measured across studies. Focusing on improving efficiency of a primary outcome in a target study, they showed that asymptotic efficiency gains require strong structural assumptions linking the primary outcome to the auxiliary outcomes. While we similarly consider settings where the primary outcome is only measured in the target study, our setting differs from \cite{parikh2025cautionary} in that we consider scenarios where auxiliary outcomes are measured in both the target and source studies.   

In this paper, we address outcome misalignment by developing an adaptive control variate estimator. Control variates are a classical technique for variance reduction, where an initial estimator is augmented with correlated quantity known to be mean zero that can be leveraged to reduce variance \citep{rubinstein1985efficiency}. Recent works have used control variates to improve efficiency in multi-source  settings \citep{Yang2020Combining,guo2022multi,barnatchez2025flexible}, where recent adaptive-borrowing methods limit the role of sources that could bias estimates \citep{han2025federated,rosenman2023combining}. Building on these works, we make two main contributions. First, we adapt the control variate framework to the outcome-misaligned setting, showing how to construct a valid control variate from the shared secondary outcome. We estimate the secondary outcome's treatment effect in the auxiliary study and transport it to the target study population, drawing on ideas from transportability and generalizability \citep{dahabreh2019generalizing,Zeng2024Efficient}. Second, following
\citep{han2025federated}, we propose a penalized control variate that manages the bias-variance trade-off when transportability of the secondary outcome is uncertain.

Our motivating application involves two randomized trials of collaborative palliative care in adults with cardiopulmonary illnesses, the ADAPT trial \citep{Bekelman2024ADAPT} and the CASA trial \citep{Bekelman2018CASA}. The primary outcome is quality of life, measured by the Functional Assessment of Chronic Illness Therapy-General (FACT-G), and it is recorded only in ADAPT. Both trials share two mental health secondary outcomes, depressive symptoms from the Patient Health Questionnaire-8 (PHQ-8) and anxiety symptoms from the Generalized Anxiety Disorder Questionnaire-7 (GAD-7). These shared measures are correlated with quality of life, and may provide efficiency gains in estimating the treatment effect on FACT-G within ADAPT.
Importantly, however, leveraging information from these shared measures can introduce bias if the secondary outcomes are not transportable between study populations. This setting directly motivates our adaptive approach, which we apply to the ADAPT and CASA trials in Section~\ref{sec:data-application}.

\section{Preliminaries}
\label{sec:preliminaries}

\subsection{Data Structure}

We consider a setting where one collects $n_0$ observations of $\bm O_i^{(0)} = (Z_i,A_i,\bX_i)$ from a \textit{source} population, and $n_1$ observations of $\bm O_i^{(1)} = (Y_i,Z_i,A_i,\bX_i)$ from  a separate \textit{target} population of interest. Here, $\bm X_i \in \mathbb{R}^d$ represents a \(d\)-dimensional vector of baseline covariates measured in both studies, $A_i \in \{0, 1\}$ is a binary treatment indicator, $Y_i$ is the primary outcome of interest, and $Z_i$ is a secondary outcome. In turn, the primary outcome $Y_i$ is only observed for units in the target population, whereas the secondary outcome $Z_i$ is observed for all units.

$\bm O_i^{(1)}$ and $\bm O_i^{(0)}$ can be combined to yield $n := n_1 + n_0$ observations of the pooled observational unit $\bm O_i = (Y_i, Z_i, A_i, \bm X_i, S_i)$ for $i = 1, \dots, n$. 
We define $S_i=1$ as membership in the target study and $S_i=0$ as membership in the auxiliary study.

\subsection{Causal Estimand}

Our goal is to estimate the average treatment effect (ATE) in the target population, while leveraging information from the source population to improve estimation efficiency \citep{han2025federated, Bareinboim2016, josey2022fusing}. Throughout, we operate under the potential outcomes framework \citep{Rubin1974Estimating,SplawaNeyman1990Application}. We let \(Y(a)\) denote the potential primary outcome under treatment level \(a\in\{0,1\}\), and $\theta_{a,Y} \eqdef \mathbb{E}[Y(a)\mid S=1]$ denote target population counterfactual primary outcome mean under treatment $A=a$. Then, the target population ATE is defined as
\[
\tau \eqdef \mathbb{E}[Y(1)-Y(0)\mid S=1]
= \theta_{1,Y}-\theta_{0,Y}.
\]
We also use the target-population secondary outcome means $\theta_{a,Z}^1=\E[Z(a)\mid S=1]$.

\subsection{Assumptions}

To identify and efficiently estimate $\tau$, we rely on the following standard assumptions for both the primary outcome \(Y\) and secondary outcome \(Z\). We begin with assumptions commonly invoked to identify causal estimands within single studies:
\begin{assumption}[Consistency]
\label{as:consistency}
    \(Y_i = A_i Y_i(1) + (1 - A_i) Y_i(0)\) and \(Z_i = A_i Z_i(1) + (1 - A_i) Z_i(0)\).
\end{assumption}
\begin{assumption}[Positivity]
\label{as:positivity}
    \(0 < \mathbb{P}(A = 1 \mid \bm X,S=s) < 1\) for $s=0,1$.
\end{assumption}
\begin{assumption}[Unconfoundedness]
\label{as:unconfoundedness}
 \(Y(a) \indep A \mid \bm X , S=1\) and \(Z(a) \indep A \mid \bm X, S=s\), $s \in \{0,1\}$.
\end{assumption}
Assumptions \ref{as:consistency}--\ref{as:unconfoundedness}  are standard conditions that ensure identifiability of causal effects within a single study, without transporting information across studies. Particularly when the source and target studies are randomized trials, these conditions will tend to hold by design, though our methods can additionally accommodate non-randomized studies when these three Assumptions hold.

In order to transport information from the source study, we make the following transportability assumption, which consists of conditional exchangeability across studies and positivity of study membership \citep{Degtiar2023,colnet2024causal}.

\begin{assumption}[Transportability of the Secondary Outcome]
\label{as:transportability}
\ 
\begin{enumerate}[
    label=\theassumption.\arabic*,
    ref=\theassumption.\arabic*
]
    \item \label{as:transport-exchangeability}
    \textbf{Mean Exchangeability of the Secondary Outcome:}
    $
    \E[Z(a) \mid \bX, S=s] = \E[Z(a) \mid \bX]
    $ for $s =0,1$.
    \item \label{as:transport-positivity}
    \textbf{Positivity of Study Membership:}
    $
    0 < \mathbb{P}(S=1 \mid \bm X) < 1.
    $
\end{enumerate}
\end{assumption}

The positivity condition in Assumption \ref{as:transport-positivity} requires sufficient overlap between the covariate distributions of the two studies, so that the source study contains individuals with the covariate profiles represented in the target population.

\subsection{Identification}
\label{sec:identification}

Under Assumptions \ref{as:consistency}--\ref{as:unconfoundedness}, $\theta_{a,Y}$ can be identified from the observed data through the following G-formula functional:
\begin{align}
\theta_{a,Y} = \psi_{a,Y}
\eqdef
\E
\left\{
\E[Y \mid \bm X, A=a, S=1]\mid S=1
\right\}.
\label{eq:id-psi-a}
\end{align}

For the shared secondary outcome, define $\psi_{a,Z}^s=\E\{\E[Z\mid\bX,A=a,S=s]\mid S=1\}$. Under Assumptions \ref{as:consistency}--\ref{as:unconfoundedness}, $\theta_{a,Z}^1=\psi_{a,Z}^1$.

The functionals $\psi^1_{a,Z}$ and $\psi^0_{a,Z}$ provide two ways to identify the same target-population counterfactual mean, $\theta^1_{a,Z}=\E[Z(a)\mid S=1]$. The functional $\psi^1_{a,Z}$ uses the observed conditional mean $\E[Z\mid \bX,A=a,S=1]$ estimated in the target population and averages it over the target population covariate distribution. The functional $\psi^0_{a,Z}$ instead uses $\E[Z\mid \bX,A=a,S=0]$ estimated in the source population and averages it over the same target population covariate distribution. This second representation is valid because Assumption \ref{as:transportability}, together with treatment exchangeability and consistency, implies that $\E[Z\mid \bX,A=a,S=1]=\E[Z\mid \bX,A=a,S=0]$, allowing the source population conditional mean to identify the same target-population quantity. Thus, under these assumptions, the population discrepancy $\psi_{a,Z}^1-\psi_{a,Z}^0$ is zero. Its estimated counterpart can be used to reduce the variance of an initial estimator for $\psi_{a,Y}$. Proofs are provided in the Supplementary Material.

\section{Control Variates Framework}
\label{sec:control_covariate_estimator}

Control variates methods---originally developed to improve efficiency in Monte Carlo estimation settings \citep{glynn2002some}---improve estimation efficiency by augmenting an initial estimator with a variance reduction term known to be mean-zero. Control variate estimators are increasingly used in the causal inference literature for improving efficiency in  incomplete and multi-source data settings \citep{Yang2020Combining,guo2022multi,barnatchez2025flexible,han2025federated,murali2026causal}. 

\subsection{Component Estimators}
\label{component_estimators}
Although the proposed framework accommodates any choices for $\hat \psi_{a,Y}$, $\hat \psi_{a,Z}^1$, and $\hat\psi_{a,Z}^0$, provided they are asymptotically linear, we use one-step estimators because they are typically asymptotically linear under relatively modest requirements on the estimation rate of nuisance functions \citep{Robins1994Estimation, Bang2005DoublyRobust}. Alternative estimators based on semiparametric efficiency theory, such as targeted maximum likelihood estimators, could also be used to construct the control variate estimator \citep{vanderLaanRubin2006}.
Throughout, we let $\hat{\mu}^Y_a(\bm X_i)$ be an estimator for the target-only outcome regression $\mu^Y_a(\bm X_i)\stackrel{\text{def}}{=} \mathbb{E}[Y_i|A_i=a,\bm X_i,S_i=1]$, and similarly let $\hat{\pi}_{a}(\bm X_i,s)$ be an estimator of $\Pr(A_i=a|\bm X_i,S_i=s)$. The augmented inverse probability weighted (AIPW) estimator for the primary outcome is given by

\begin{equation*}
    \hat{\psi}_{a,Y} = \frac{1}{n} \sum_{i=1}^n \frac{S_i}{n_1/n}\left[ \hat{\mu}^Y_a(\bm X_i) + \frac{1(A_i=a)}{\hat{\pi}_a(\bm X_i,1)} (Y_i - \hat{\mu}^Y_a(\bm X_i)) \right].
\end{equation*}

One can then  analogously construct an AIPW estimator for the target population secondary potential outcome counterfactual mean:
\begin{equation*}
    \hat{\psi}_{a,Z}^1 = \frac{1}{n} \sum_{i=1}^n \frac{S_i}{n_1/n} \left[ \hat{\mu}^Z_a(\bm X_i,1) + \frac{1(A_i=a)}{\hat{\pi}_a(\bm X_i,1)} (Z_i - \hat{\mu}_a^Z(\bm X_i,1)) \right].
\end{equation*}
where $\hat{\mu}^Z_a(\bm X_i,s)$ is an estimate of $\mu^Z_a(\bm X_i,s)\stackrel{\text{def}}{=}\mathbb{E}[Z_i|A_i=a,\bm X_i,S=s]$, where Assumption \ref{as:transportability} implies $\mathbb{E}[Z_i|A_i=a,\bm X_i,S=1]=\mathbb{E}[Z_i|A_i=a,\bm X_i,S=0]$. 
To estimate the secondary potential outcome mean in the target study using auxiliary data from the source study, we adopt a doubly robust transport estimator following \cite{rudolph2017robust} and \cite{dahabreh2019generalizing}. Let   ${\kappa}(\bm X) = \mathbb{P}(S=1|\bm X)$, with corresponding estimator  $\hat \kappa(\mathbf X)$. Then, the estimator for the transportation functional $\psi_{a,Z}^0$ is
\begin{equation*}
\hat \psi_{a,Z}^{0} = \frac{1}{n} \sum_{i=1}^n\frac{1}{n_1/n} \left[ S_i \cdot \hat \mu_a^{Z}(\bm X_{i},0)+(1-S_{i})\frac{1(A_{i}=a)\hat{\kappa}(\bm X_{i})}{\hat{\pi}_{a}(\bm X_{i},0)(1-\hat{\kappa}(\bm X_{i}))}\{Z_{i}-\hat{\mu}_{a}^Z(\bm X_{i},0)\}\right].
\end{equation*}
Importantly, Assumption \ref{as:transportability} ensures that $\hat \psi_{a,Z}^{1} - \hat \psi_{a,Z}^{0} \xrightarrow{p} 0$, which can then be leveraged for efficiency gains.

In principle, all nuisance functions can be estimated with either  flexible machine-learning methods or prespecified parametric models. When combined with cross-fitting and appropriate convergence-rate conditions, these estimators  accommodate flexible estimation of the above nuisances while still enabling valid large-sample inference \citep{kennedy2024semiparametric}.

\subsection{The Unpenalized Control Variate Estimator}
\label{sec:oracle_cv}
For simplicity, we focus on a single shared secondary outcome; the extension to multiple shared secondary outcomes is straightforward and described in the Supplementary Material.

For treatment level $a$, define the secondary-outcome discrepancy as $\hat{d}_a=\hat{\psi}_{a,Z}^1-\hat{\psi}_{a,Z}^0$. The control variate estimator is
\begin{align}
\hat{\psi}_{a,\mathrm{CV}}(b)
=
\hat{\psi}_{a,Y}
-
b\left(
\hat{\psi}_{a,Z}^1-\hat{\psi}_{a,Z}^0
\right),
\qquad b\in\mathbb{R},
\label{eq:cv_estimator}
\end{align}
The coefficient $b$ controls how much the source-study information contributes to the estimator through the difference between the two secondary outcome estimates.

Under Assumption~\ref{as:transportability}, the functionals $\psi_{a,Z}^1$ and $\psi_{a,Z}^0$ identify the same target-population secondary outcome mean, $\theta_{a,Z}^1$, so the discrepancy $\hat{d}_a=\hat{\psi}_{a,Z}^1-\hat{\psi}_{a,Z}^0$ is asymptotically centered at zero. Thus, when exchangeability holds, including the term $b\hat{d}_a$ in the control variate estimator does not introduce asymptotic bias. If $\hat{d}_a$ is correlated with $\hat{\psi}_{a,Y}$, an appropriate choice of $b$ can also reduce variance and improve precision. Let $\Gamma_a$ and $V_a$ denote the covariance and variance on the influence-function scale, defined below. Among estimators of the form \eqref{eq:cv_estimator}, the variance-minimizing coefficient is $b_a^\star=\Gamma_a/V_a$, for $V_a>0$.

Therefore, when exchangeability holds and the secondary outcome is informative about the primary outcome, using $b_a^\star$ can reduce variance relative to the target study only estimator without introducing asymptotic bias. The naive estimator relies on the secondary-outcome discrepancy being centered at zero. When exchangeability fails, this discrepancy may have a nonzero limit, and a nonzero control variate adjustment can introduce bias. The next section therefore develops a data-adaptive estimator of $b$ that reduces borrowing when the secondary-outcome estimates indicate incompatibility between the two studies.

To estimate $\Gamma_a$ and $V_a$, we use the asymptotically linear representations of the component estimators. Specifically, an estimator $\hat{\psi}$ is asymptotically linear for its target parameter $\psi$ if $\hat{\psi}-\psi=n^{-1}\sum_{i=1}^n\phi(O_i)+o_p(n^{-1/2})$, where $\phi(O)$ is referred to as the influence function of $\hat{\psi}$ \citep{vanderVaart1998,bickel1993efficient}. Let $\phi_{a,Y}(O)$ denote the influence function of $\hat{\psi}_{a,Y}$ and let $\phi_{d_a}(O)=\phi_{a,Z}^1(O)-\phi_{a,Z}^0(O)$ denote the influence function of $\hat d_a$. Writing $\Gamma_a=\operatorname{Cov}\{\phi_{a,Y}(O),\phi_{d_a}(O)\}$ and $V_a=\operatorname{Var}\{\phi_{d_a}(O)\}$, one can then construct estimates through their empirical analogues $\hat{\Gamma}_a=\widehat{\operatorname{Cov}}\{\hat{\phi}_{a,Y}(O),\hat{\phi}_{d_a}(O)\}$ and $\hat{V}_a=\widehat{\operatorname{Var}}\{\hat{\phi}_{d_a}(O)\}$.

Recalling our estimand of interest is  the ATE $\tau$, we note a control variates estimator for $\tau$ can similarly be constructed directly on the ATE scale through
\begin{align*}
&\hat \psi_{\text{CV}} = \hat \psi_Y - \hat b^\star \cdot \hat d,  & \hat \psi_Y = \hat \psi_{1,Y} - \hat \psi_{0,Y} \\
& \hat d = \hat d_1 - \hat d_0, &\hat b^\star = \hat \Gamma / \hat V.
\end{align*}
where $\Gamma = \text{Cov}(\phi_Y, \phi_d)$, $V = \text{Var}(\phi_d)$, $\phi_Y = \phi_{1,Y}-\phi_{0,Y}$, and $\phi_d = \phi_{d_1}- \phi_{d_0}$. To keep notation compact throughout, however, we continue to focus on estimators for $\psi_{a,Y}$, where the extension to contrasts like $\tau$ amounts to applying our proposed methods directly on the difference scale of each component estimator.

\section{Data-Adaptive Estimation}
\label{sec:methods-data-adaptive}

To leverage the secondary outcome $Z$ from the source study while mitigating bias from potential violations of  Assumption \ref{as:transportability}, we propose a data-adaptive approach to estimate the control variate coefficient $b$.

\subsection{Penalized Estimation and Tuning Parameter Selection}
\label{sec}

We define an objective function to balance variance reduction with protection against bias due to the secondary-outcome discrepancy, $\hat d_a$. The penalized objective function is analogous to the penalty considered in \citet{han2025federated}:
\begin{equation}
\hat{b}_a = \underset{b \in \mathbb{R}}{\arg \min} \left\{ b^2\hat V_a-2b\hat\Gamma_a + \lambda |b| \hat d_a^2 \right\}.
\label{optimize}
\end{equation}
The loss function  in \eqref{optimize} characterizes a bias-variance tradeoff. Intuitively, non-zero values of $b$ near $b_a^\star$ will reduce the variance  of $\hat \psi_{a,\text{CV}}(b)$, at the risk of incurring bias when Assumption \ref{as:transportability} is violated. The tuning parameter $\lambda$ controls the degree to which these discrepancies are penalized, with larger values shrinking the control variate adjustment toward zero.

\begin{proposition}
For a given tuning parameter $\lambda$, the $\hat{b}_a$ that minimizes the penalized objective function in Equation \eqref{optimize} is $\hat{b}_a = \operatorname{sign}(\hat\Gamma_a) \cdot \max \left(0, \frac{|\hat\Gamma_a| - \frac{1}{2} \lambda \hat d_a^2}{\hat V_a}\right)$.
\label{b_hat_solution}
\end{proposition}

Proposition \ref{b_hat_solution} demonstrates how $\hat{b}_a$ responds to the magnitude of the observed discrepancy $\hat d_a$. When $\hat d_a^2$ is small, the penalty has little effect and $\hat{b}_a$ can remain nonzero. Conversely, the penalty becomes stronger when  $\hat d_a^2$ is large and shrinks $\hat{b}_a$ toward zero, effectively allowing $\hat b_a$ to adapt to the degree of agreement between the two secondary outcome estimators.

We select the tuning parameter $\lambda$ using $K$-fold cross-validation. Specifically, for each candidate value of $\lambda$ we compare the penalized estimate from the training folds with the target-only estimate in the held-out fold. We minimize the average squared difference, a proxy for mean squared error. 

\subsection{Convergence Behavior of $\hat{b}_a$}

Let $d_a=\psi_{a,Z}^1-\psi_{a,Z}^0$. Conditional mean exchangeability implies $d_a=0$, although differences across covariate strata may also average to zero. On the ATE scale, differences common to both treatment arms cancel. The following theorem concerns a rate-scaled penalty.
\begin{theorem}
\label{thm:bhat_convergence}
Suppose $\lambda\to\infty$ and $\lambda/n\to0$ in probability. Suppose the three component estimators are jointly asymptotically linear with finite second moments, $\hat\Gamma_a \xrightarrow{p}\Gamma_a$, and $\hat V_a\xrightarrow{p} V_a>0$ and that Assumptions \ref{as:consistency}--\ref{as:unconfoundedness} hold. Then
\begin{itemize}
\item If $d_a=0$,
$
\hat{b}_a \xrightarrow{p}
\frac{\Gamma_a}{V_a}
=
b_a^\star
$ 
\item If $d_a\ne0$ is fixed, $P(\hat b_a=0)\to1$.
\end{itemize}
In either scenario, we then have $ \hat{\psi}_{a,\mathrm{CV}} \xrightarrow{p} \psi_{a,Y}$.
\end{theorem}

Intuitively, when $d_a=0$ $\hat d_a^2=O_p(1/n)$, so the penalty becomes negligible asymptotically, whereas for $d_a\neq 0$ the penalty exceeds the selection threshold with probability tending to one.

\subsection{Inference}

For a fixed $b$, the control variate estimator has influence function $\phi_{a,Y}(\bm O)-b\phi_{d_a}(\bm O)$ so that its asymptotic variance is  $\operatorname{Var}\{\phi_{a,Y}(\bm O)-b\phi_{d_a}(\bm O)\}$. Theorem~\ref{thm:asym-dist} describes the asymptotic behavior of our proposed adaptive estimator when $b$ is replaced by the data-adaptive coefficient $\hat b_a$.

\begin{theorem}
\label{thm:asym-dist}
Under the conditions of Theorem~\ref{thm:bhat_convergence},
\begin{itemize}
\item If $d_a=0$, we have
$
\sqrt{n}
\left(
\hat{\psi}_{a,\mathrm{CV}} - \psi_{a,Y} \right)
\xrightarrow{d}
N
\left(
0,
\operatorname{Var}(\phi_{a,Y})
-
\frac{\Gamma_a^2}{V_a}
\right).
$
\item If $d_a\ne0$ is fixed, we have
$
\sqrt{n}
\left(
\hat{\psi}_{a,\mathrm{CV}} - \psi_{a,Y}
\right)
\xrightarrow{d}
N
\left(
0,
\operatorname{Var}(\phi_{a,Y})
\right).
$
\end{itemize}
\end{theorem}

We estimate the standard error as $\widehat{\mathrm{SE}}(\hat{\psi}_{a,\mathrm{CV}})=\sqrt{\widehat{\mathrm{Var}}(\hat{\phi}_{a,Y}-\hat{b}_a\hat{\phi}_{d_a})/n}$ and construct confidence intervals using the usual Wald form, $\hat{\psi}_{a,\mathrm{CV}} \pm z_{1-\alpha/2}\widehat{\mathrm{SE}}(\hat{\psi}_{a,\mathrm{CV}})$.  The target-study AIPW estimators are consistent when either the outcome regression or the treatment probability is consistently estimated \citep{kennedy2024semiparametric}. For the transported mean, consistency requires either a correct source outcome regression or a correct residual weight involving both the treatment and study-membership probabilities.

\section{Simulation}
\label{sec:simulation}

We next conduct simulation studies to evaluate the finite-sample performance of the proposed adaptive control variate estimator. We compare it with two benchmark estimators: the Target-Only AIPW estimator and the naive control variate estimator, which uses the unpenalized variance-minimizing coefficient  outlined in Section \ref{sec:oracle_cv}. We report additional simulation results that investigate the performance of our proposed methods in the presence of multiple auxiliary outcomes in the Supplementary Material.

\subsection{Data Generation}
\label{data_generation}

The data-generating process simulates data from two distinct populations: a target population (Study 1, $S=1$), where the primary outcome is observed, and a source population (Study 0, $S=0$), where it is not. We first generate five independent baseline covariates for each individual, $X_{ij} \sim \mathcal{N}(0,1)$ for $j=1,\ldots,5$, defining $\bm X_i = (X_{i1},\ldots,X_{i5})^\top$ and $\bar X_i = \sum_{j=1}^5 X_{ij}/5$. To induce covariate shift across studies, study membership is generated according to $\mathbb{P}(S_i=1 \mid \bm X_i)=\text{logit}^{-1}(\alpha_{0,S}+\alpha_{1,S} \bar X_i)$. Consistent with our motivating application involving randomized trials, a binary treatment $A_i$ is randomized with probabilities that differ by study membership, with $\mathbb{P}(A_i=1\mid S_i=1)=p_{A1}$ in the target study and $\mathbb{P}(A_i=1\mid S_i=0)=p_{A0}$ in the source study. 
To explore the performance of our methods under violations to Assumption \ref{as:transportability}, we generate the secondary outcome $Z_i$ according to
\[
Z_i=\beta_0+\beta_1A_i+\beta_2 \bar X_i+\beta_3A_i \bar X_i+ (1-S)\delta\cdot (A_i + A_i \bar X_i) + \epsilon_{Z,i}, \text{ where  } \ \epsilon_{Z,i}\sim \mathcal{N}(0,\sigma_Z^2)
\] 
Above, the parameter $\delta$ controls the magnitude of the exchangeability violation, with $\delta=0$ implying Assumption \ref{as:transportability} is satisfied, and large $|\delta|$ implying large violations to Assumption \ref{as:transportability}. Finally, the primary outcome $Y$ is observed only for individuals in the target study and is generated as $Y_i=\gamma_0+\gamma_1A_i+\gamma_2\bar X_i+\gamma_3Z_i+\epsilon_{Y,i}$, where $\epsilon_{Y,i}\sim \mathcal{N}(0,\sigma_Y^2)$. The parameter $\gamma_3$ governs the strength of the association between the primary and secondary outcomes, which determines the potential for variance reduction. In our baseline results, we set $\gamma_3=0.5$, which corresponds to a partial $R^2$ of approximately $86.2\%$. We report additional results with $\gamma_3 \in \{0.25,1\}$---corresponding to partial $R^2$ values of approximately $61.0\%$ and $96.2\%$, respectively---in the Supplementary Material. Supplement D gives the fixed parameter values.

We estimate all nuisance functions using parametric regression models based on $X_1,\ldots,X_5$. Specifically, the conditional means of the primary and secondary outcomes, $\mu_a(\bX,1)^Y$ and $\mu_a(\bX,S)^Z$, are estimated using linear regression within the relevant treatment and study groups. We use the known randomization probabilities and estimate the probability of target-study membership using logistic regression applied to the combined data. Estimated study-membership probabilities are truncated to $[0.01,0.99]$. Each combination of sample size ($n=100,250,500,1000,2000$) and violation ($\delta=0,0.1,0.75,1.25,2$) was evaluated in 1,000 replications.

\subsection{Simulation Results}
\label{simulation_result}

\begin{figure}[htbp]
    \centering
    \includegraphics[width=0.9\linewidth]{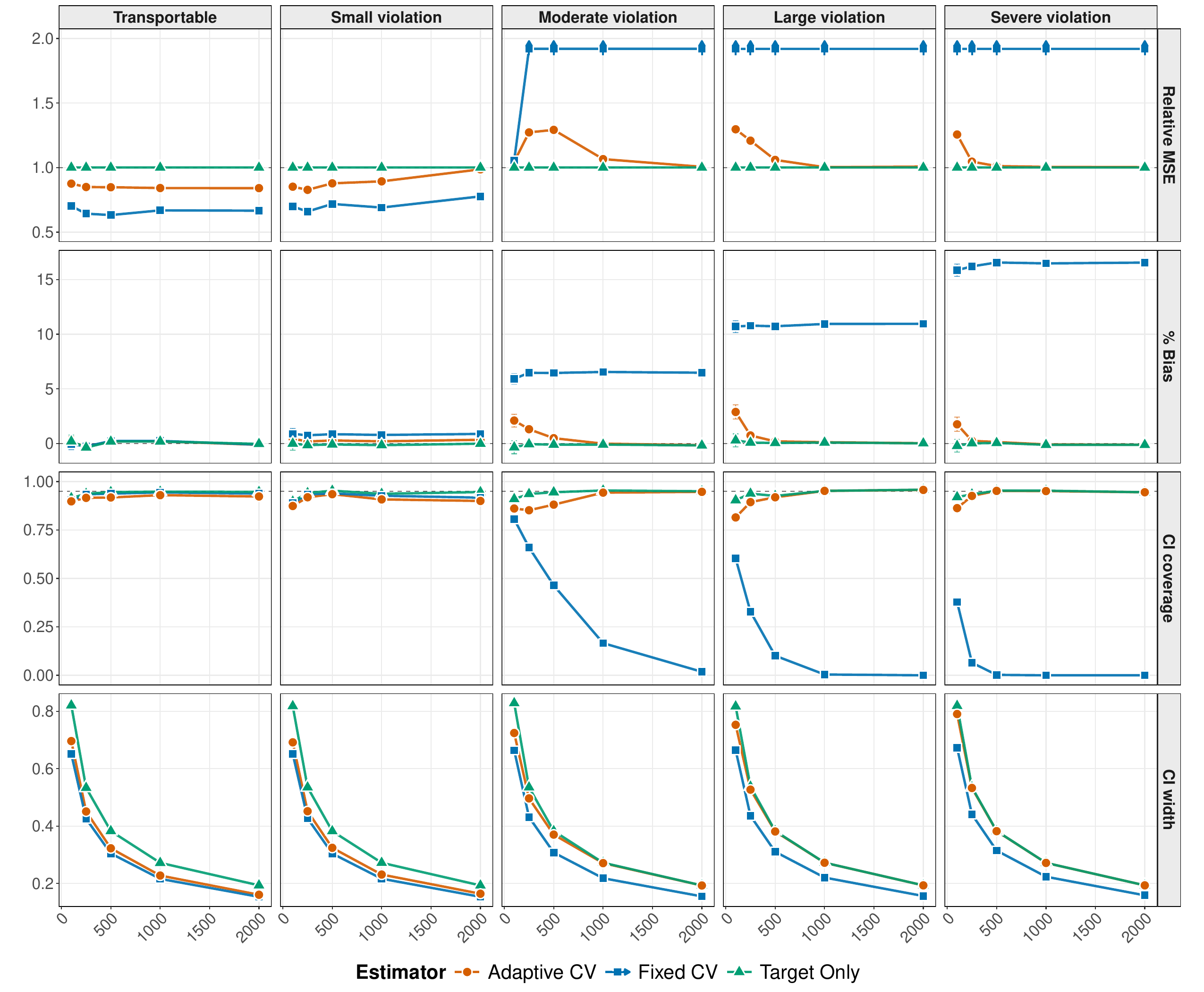}
    \caption{Operating characteristics of penalized control variates estimator under the proposed data-adaptive tuning procedure, as well as the unpenalized control variates estimator and target only estimator. Relative MSEs greater than 2 are truncated to avoid distorting the figure scale. $\gamma_3$ is fixed at 0.5.}
    \label{fig:cv_mse_coverage}
\end{figure}

Figure \ref{fig:cv_mse_coverage} displays the performance of our data-adaptive estimator, where we continue to consider the target-only and unpenalized control variates estimators as benchmarks.

When exchangeability holds ($\delta=0$), the adaptive control variate estimator performs similarly to the fixed control variate estimator, with lower relative MSE than the target-only estimator across sample sizes. Both control variate estimators exhibit little bias and attain approximately nominal 95\% confidence interval coverage. Its confidence intervals are also narrower than those from the target-only estimator, reflecting the efficiency gain from borrowing auxiliary information.

Under small to moderate violations of exchangeability, the results illustrate a clear bias--variance tradeoff. Under a small violation, the adaptive estimator has slightly greater bias than the target-only estimator and somewhat lower confidence interval coverage, but it achieves lower MSE and narrower confidence intervals. Under a moderate violation, however, this tradeoff becomes less favorable at smaller sample sizes. In particular, when the sample size is 500 or smaller, the adaptive estimator can have noticeable bias and confidence interval undercoverage. At $n=500$ and $\delta=0.75$, adaptive MSE was 1.29 times the target-only MSE and coverage was 88.1\%. Importantly, small discrepancies can be difficult to detect with small sample sizes, a challenge similarly highlighted by \citep{han2025federated}. Notably, for larger sample sizes the adaptive estimator is able to more reliably detect smaller discrepancies and limit borrowing.

Under large and severe violations of transportability, the fixed estimator continued to borrow from the auxiliary study even when the secondary outcome effects differed substantially across studies. Its bias remained large and its MSE was higher than that of the target-only estimator. In contrast, the adaptive estimator increasingly downweights the biased correction term as the violation becomes easier to detect. As a result, its bias decreases with sample size, while its MSE and confidence interval properties move toward those of the target-only estimator, consistent with Theorem \ref{thm:asym-dist}. 

In practice, it will generally be difficult to assess whether the transportability Assumption \ref{as:transportability} holds a priori. Our results suggest that the adaptive procedure can use shared secondary outcomes to improve precision for the primary treatment effect while limiting borrowing when Assumption \ref{as:transportability} fails, although small violations can be difficult to detect with small sample sizes. In principle, one can employ stronger penalization in small samples to aid in detecting possible small violations, though this penalization will typically sacrifice efficiency gains in finite samples when Assumption \ref{as:transportability} is valid.
\section{Application: CASA and ADAPT Trials}
\label{sec:data-application}

We applied the proposed estimators in two randomized trials of collaborative palliative care that assessed quality of life with different primary outcome instruments. The Advancing Symptom Alleviation With Palliative Treatment (ADAPT) trial enrolled adults with chronic obstructive pulmonary disease, heart failure, or interstitial lung disease whose quality of life remained poor despite usual management \citep{Bekelman2024ADAPT}, whereas the Collaborative Care to Alleviate Symptoms and Adjust to Illness (CASA) trial enrolled adults with heart failure \citep{Bekelman2018CASA}. Both trials compared usual care with six-month interventions in which a registered nurse managed symptoms, a social worker provided structured counseling, and a collaborative care team reviewed participants' care \citep{Lange2026}. We considered two ADAPT cohorts: participants with heart failure (ADAPT-HF) and participants with any eligible indication (ADAPT-ALL). To help ensure the two trial populations had comparable baseline populations, we restricted ADAPT to participants with heart failure. To assess whether data fusion could still improve precision when the trials enrolled patients with different conditions, we also included the full ADAPT cohort in a separate analysis.

We considered multiple analyses that swapped the roles of ADAPT and CASA  as the target and auxiliary studies, resulting in four total analyses given the two ADAPT cohorts.
For ADAPT, the primary outcome was change from baseline to six months in the Functional Assessment of Chronic Illness Therapy-General (FACT-G) score, which ranges from 0 to 108, with higher scores indicating better quality of life. The primary outcome for CASA was the six-month change in the Kansas City Cardiomyopathy Questionnaire (KCCQ) overall summary score. The KCCQ ranges from 0 to 100, with higher scores similarly indicating better health status. In each comparison, we used primary outcome data only from the study being treated as the target population. Throughout, our causal estimand was the average treatment effect of collaborative palliative care $(A=1)$ relative to usual care $(A=0)$ in the target population: $\tau = \E\left\{Y(1)-Y(0)\mid S=1\right\}.$

Despite differences in primary outcomes, both ADAPT and CASA collected brief measures of depressive and anxiety symptoms which function as secondary outcomes that can be leveraged for efficiency gains. We constructed control variates from six-month changes in the Patient Health Questionnaire-8 (PHQ-8, range 0 to 24) and the Generalized Anxiety Disorder Questionnaire-7 (GAD-7, range 0 to 21).

We used multiple imputation by chained equations \citep{van2011mice} to address missing baseline covariates, where we excluded participants with missing treatment assignment or secondary-outcome change scores before generating 20 imputed datasets. Each target analysis additionally excluded participants with missing primary outcomes. The resulting ADAPT-HF samples contained 82 participants in the target role and 89 in the auxiliary role. Corresponding sample sizes were 242 and 259 for ADAPT-ALL and 108 and 113 for CASA. Among the retained participants, no baseline covariate was missing for more than two individuals. To interpret our resulting estimates of $\tau$ as the average treatment effect in the corresponding target population, we assume that retained participants have the same baseline covariate distribution as the full cohort and that within treatment arms and given those covariates, retained and excluded participants have the same mean six-month change in the primary outcome. Without these assumptions, $\tau$ can be interpreted as an adjusted difference in mean change between treatment arms among retained participants.

Analogous to our simulation study, we constructed a target-only, unpenalized and adaptive control variate estimator of $\tau$, where we used AIPW to construct  each component estimators as described in Section \ref{sec:control_covariate_estimator}. Since we use two secondary outcomes (PHQ-8 and GAD-7), we use a multivariate extension of our proposed estimation procedure which allows for multiple control variates. This extension is outlined in the Supplementary Material. We fit all three estimators separately in each of the twenty completed datasets. Within each dataset, five-fold cross-validation selected the adaptive tuning parameter $\lambda$ from a prespecified grid. We pooled the point estimates and variances using Rubin's rules to account for both within-imputation estimation variability and between-imputation variability. Complete details on our data preparation and methods implementation are provided in the Supplementary Material.

\subsection{Results}

\begin{figure}[htbp]
    \centering
    \includegraphics[width=\linewidth]{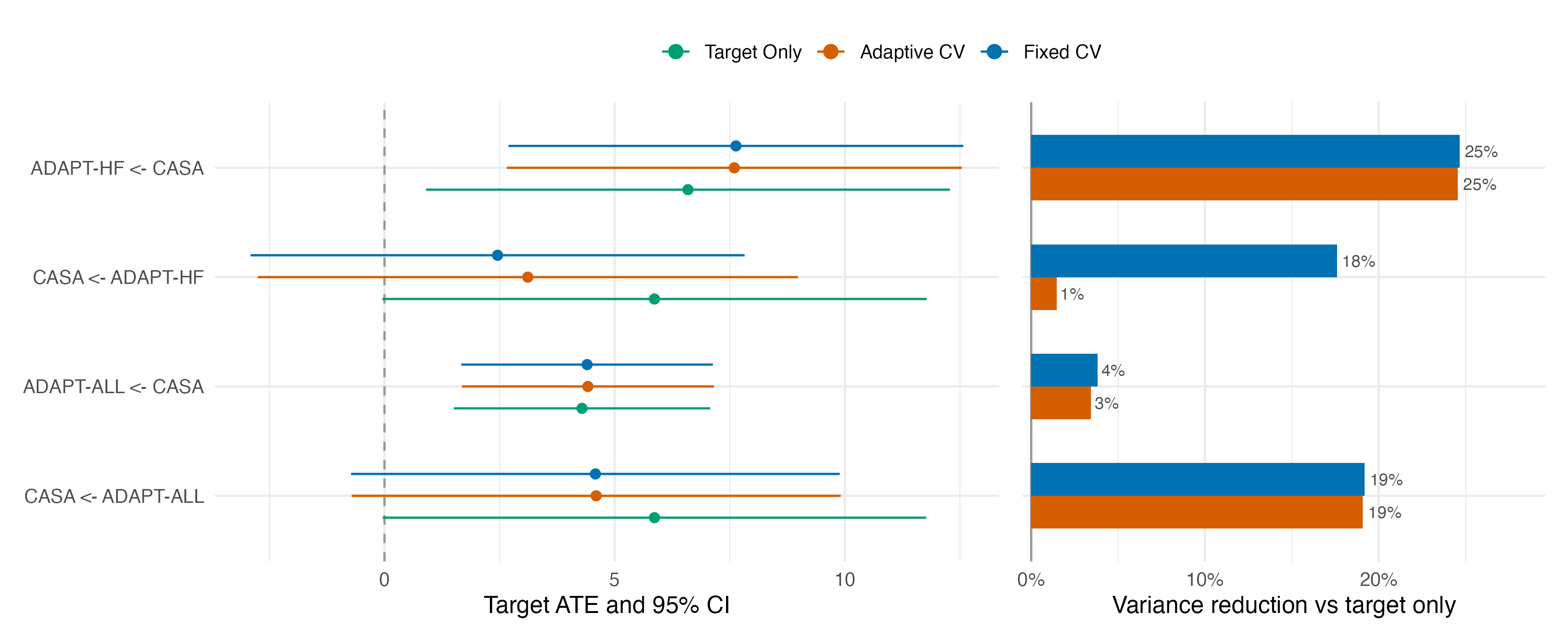}
    \caption{Estimated average treatment effects and variance reductions for the four ADAPT and CASA comparisons. The left panel shows point estimates and 95 percent confidence intervals for the target-only, adaptive control variate (CV), and fixed CV estimators. Effects are measured in FACT-G points for ADAPT targets and KCCQ points for CASA targets. Each arrow points from the auxiliary study to the target study. The right panel shows percentage reductions in estimated variance relative to the target-only estimator. Estimates and variances were pooled across twenty imputed datasets using Rubin's rules. }
    \label{fig:application_results}
\end{figure}

With ADAPT-HF as the target and CASA as the auxiliary study, both control variate estimators reduced estimated variance by 25 percent relative to the target-only analysis (Figure~\ref{fig:application_results}). The target-only FACT-G effect estimate was 6.59 points (95 percent confidence interval [CI], 0.90 to 12.28). The adaptive estimate was 7.60 points (95 percent CI, 2.66 to 12.54), compared with 7.63 points (2.69 to 12.57) for the fixed estimator, where these similar point estimates imply little evidence of violations to Assumption \ref{as:transportability}.

When swapping the roles of target and auxiliary studies, we see notably different behavior from the adaptive estimate. For CASA, the target-only KCCQ effect estimate was 5.86 points (95 percent CI, $-0.05$ to 11.78). The adaptive estimate was 3.11 points ($-2.76$ to 8.98), between the target-only and fixed estimates. The fixed estimate was 2.46 points ($-2.91$ to 7.82). Estimated variance decreased by 1 percent for the adaptive estimator and 18 percent for the fixed estimator, consistent with the adaptive estimator detecting a possible violation of Assumption \ref{as:transportability}, although the adaptive estimate remained closer to the fixed estimate. All three confidence intervals included zero.

Treating the broader ADAPT-ALL cohort as the target study increased the overall target sample size to more than twice the size of the CASA auxiliary sample. Both control variates estimators achieved smaller estimated variance reduction relative to the target only estimator. The adaptive and fixed estimators achieved estimated variance reductions of 3 and 4 percent, respectively, where this limited gain in precision was consistent with the smaller auxiliary sample relative to the target sample.

Finally, we considered a setting where we treated CASA as the target study and the ADAPT-ALL cohort as the auxiliary study.  Both the adaptive and fixed control variate estimates were similar, with point estimates slightly below the target-only estimate and estimated variance reductions of 19 percent. Notably, including ADAPT participants with other indications made little difference to how much the adaptive estimator borrowed relative to the fixed estimator in this comparison. The target-study and transported estimates for PHQ-8 and GAD-7 were similar, but this alone does not establish transportability or tell us whether the effect on the primary outcome varies by indication. When ADAPT-ALL is the target, there is a further concern: CASA enrolled only participants with heart failure and may not cover the full range of baseline characteristics in ADAPT-ALL.
\FloatBarrier
\section{Discussion}
\label{sec:discussion}

As researchers increasingly rely on tools from data fusion for efficiency gains in multi-study settings,  outcome misalignment remains a common challenge. In this study, we developed an adaptive control variate estimator for enabling data fusion under misalignment of the target study's primary outcome, provided there exist shared secondary outcomes across studies. Our proposed estimator uses the discrepancy between target-study and transported secondary-outcome estimates to determine how much information should be borrowed from the auxiliary study.

When the secondary-outcome discrepancy is zero, the rate-scaled adaptive estimator approaches the variance-minimizing control variate estimator and can improve efficiency relative to the target-only estimator. At a fixed nonzero discrepancy, the penalty shrinks the coefficient to zero. In the simulations, the cross-validated estimator achieved efficiency gains under exchangeability and limited borrowing under large violations. Moderate violations still led to undercoverage.

The ADAPT-HF and CASA application showed the same pattern. When ADAPT-HF was the target study, the adaptive estimator borrowed information from CASA and reduced the estimated variance relative to the target-only estimator. In the reverse direction, the adaptive KCCQ estimate moved from 5.86 to 3.11 points, closer to the fixed estimate of 2.46, with only a 1 percent reduction in estimated variance. Reporting both the shift in the effect estimate and the change in precision helps interpret the contribution of the auxiliary study.

Future work could extend the proposed framework to incorporate alternative identification strategies for transporting secondary-outcome information across studies. Our current approach relies on Assumption \ref{as:transportability}, which requires conditional exchangeability of the secondary potential outcomes across studies given baseline covariates. Weaker identification conditions may be available when additional post-treatment information is observed, for example through mediator-based transportability assumptions \citep{rudolph2022efficiently}. More generally, different identifying assumptions can lead to different source-based estimators of the same target-population secondary-outcome mean, $\hat\psi_{a,Z}^0$. Each such estimator could be paired with the target-study estimator $\hat\psi_{a,Z}^1$ to construct a separate control variate. Finally, future work could explore wider penalization strategies to improve finite sample performance, particularly for settings with difficult to detect violations of Assumption \ref{as:transportability}.

\subsubsection*{Code and Data Availability}

Code used to reproduce the simulation studies and analyses presented in this manuscript is available at \url{https://github.com/kjosey/adaptive-fusion}.
The ADAPT and CASA study data are not publicly available and require data use agreements for access.

\subsubsection*{Funding and Acknowledgements}
This work was supported by National Institutes of Health (NIH) grant T32HL139426.

\subsubsection*{AI Use Disclosure}
Large language models were used to assist with code development and review, and for copy-editing of the manuscript. All methodological development, analyses, and conclusions are the authors' own, and the authors take full responsibility for the content of the manuscript.

\clearpage
\bibliographystyle{apalike}
\bibliography{ref}

\clearpage
\appendix
\setcounter{figure}{0}
\renewcommand{\thefigure}{S\arabic{figure}}
\renewcommand{\theHfigure}{supp.\arabic{figure}}
\begin{center}\Large\textbf{Supplementary Material}\\[4pt]\large Adaptive Data Fusion with Misaligned Outcomes Using Control Variates\end{center}

\section{Identification Results}
\label{sec:identification_proofs}

The below identification results are established in previous works on transportability \citep{rudolph2017robust,dahabreh2019generalizing,Zeng2024Efficient}. We provide them below for convenience:

\begin{align*}
    \theta_{a,Y} &= E[Y(a) | S = 1] && \text{(Definition)} \\
           &= E_{\mathbf{X}\mid S=1}\{E[Y(a) | \mathbf{X}, S = 1]\} && \text{(Law of Total Expectation)} \\
           &= E_{\mathbf{X}\mid S=1}\{E[Y(a) | \mathbf{X}, A = a, S = 1]\} && \text{(Unconfoundedness)} \\
           &= E_{\mathbf{X}\mid S=1}\{E[Y | \mathbf{X}, A = a, S = 1]\} && \text{(Consistency \& SUTVA)}
\end{align*}

\begin{align*}
    \theta^1_{a,Z} &= E[Z(a) | S = 1] && \text{(Definition)} \\
           &= E_{\mathbf{X}\mid S=1}\{E[Z(a) | \mathbf{X}, S = 1]\} && \text{(Law of Total Expectation)} \\
           &= E_{\mathbf{X}\mid S=1}\{E[Z(a) | \mathbf{X}, A = a, S = 1]\} && \text{(Unconfoundedness within Study 1)} \\
           &= E_{\mathbf{X}\mid S=1}\{E[Z | \mathbf{X}, A = a, S = 1]\} && \text{(Consistency \& SUTVA)}
\end{align*}

For the transported, Study 0-based secondary potential outcome averages, we have
\begin{align*}
\theta^1_{a,Z} &= E[Z(a) \mid S = 1] && \text{(Definition)} \\
&= E_{\mathbf{X}\mid S=1}\{E[Z(a) \mid \mathbf{X}, S = 1]\} && \text{(Law of Total Expectation)} \\
&= E_{\mathbf{X}\mid S=1}[E[Z(a) \mid \mathbf{X}, S = 0]] && \text{(Mean exchangeability across studies)} \\
&= E_{\mathbf{X}\mid S=1}[E[Z(a) \mid \mathbf{X}, A = a, S = 0]] && \text{(Unconfoundedness within Study 0)} \\
&= E_{\mathbf{X}\mid S=1}[E[Z \mid \mathbf{X}, A = a, S = 0]] && \text{(Consistency \& SUTVA)}
\end{align*}

\section{Proofs}
\label{sec:proofs}

Throughout these proofs, we fix treatment arm $a$ and write $b$, $b^\star$, $\Gamma$, $V$, $\phi_Y$, and $\phi_d$ for $b_a$, $b_a^\star$, $\Gamma_a$, $V_a$, $\phi_{a,Y}$, and $\phi_{d_a}$, respectively. We use the same convention for their estimates.

\subsection*{Proof of Proposition 1}

Let
\[
\hat{d}_a = \hat{\psi}^1_{a,Z} - \hat{\psi}^0_{a,Z}, \quad \hat\Gamma = \widehat{\mathrm{Cov}}(\hat\phi_{Y},\hat\phi_{d}), \quad \hat V = \widehat{\mathrm{Var}}(\hat\phi_{d}).
\]
Expanding the variance term in (3) and dropping constants that do not depend on $b$, the objective becomes
\[
L(b) = -2b\hat\Gamma + b^2 \hat V + \lambda |b| \hat{d}_a^2 .
\]
If $\hat V=0$, then $\hat\Gamma=0$ and $L(b)=\lambda |b|\hat d_a^2$. When $\lambda\hat d_a^2>0$, zero is the unique minimizer. When $\lambda\hat d_a^2=0$, all coefficients minimize the objective and we take $\hat b=0$ by convention.

Now assume $\hat V>0$, so that $L$ is strictly convex and its minimizer is unique. Because of the absolute value in $\lambda|b|$, we solve separately over $b > 0$ and $b < 0$. On $b > 0$, setting $dL/db = -2\hat\Gamma + 2b\hat V + \lambda \hat{d}_a^2$ to zero gives $b = (\hat\Gamma - \tfrac{1}{2}\lambda \hat{d}_a^2)/\hat V$, which is consistent with $b > 0$ only when $\hat\Gamma > \tfrac{1}{2}\lambda \hat{d}_a^2$. On $b < 0$, the analogous calculation gives $b = (\hat\Gamma + \tfrac{1}{2}\lambda \hat{d}_a^2)/\hat V$, consistent with $b < 0$ only when $\hat\Gamma < -\tfrac{1}{2}\lambda \hat{d}_a^2$. When $|\hat\Gamma| \leq \tfrac{1}{2}\lambda \hat{d}_a^2$ neither case applies and the minimizer is $\hat{b} = 0$. Combining,
\[
\hat{b} =
\begin{cases}
\displaystyle \frac{\hat\Gamma - \operatorname{sign}(\hat\Gamma)\tfrac{1}{2} \lambda \hat{d}_a^2}{\hat V}, & \text{if } |\hat\Gamma| > \tfrac{1}{2} \lambda \hat{d}_a^2,\\[8pt]
0, & \text{if } |\hat\Gamma| \leq \tfrac{1}{2} \lambda \hat{d}_a^2,
\end{cases}
\]
which can be written in the soft-thresholding form
\[
\hat{b} = \operatorname{sign}(\hat\Gamma) \max \left\{ 0, \, \frac{|\hat\Gamma| - \tfrac{1}{2} \lambda \hat{d}_a^2}{\hat V} \right\} .
\]

\subsection*{Proof of Theorem 1}
Recall:
\[
\hat d_a = \hat{\psi}^1_{a,Z} - \hat{\psi}^0_{a,Z}, \quad
\Gamma = \mathrm{Cov}(\phi_{Y}, \phi_{d}), \quad
V = \mathrm{Var}(\phi_{d}),
\]
where $\phi_Y$ and $\phi_d$ are the influence functions of $\hat{\psi}_{a,Y}$ and $\hat d_a$, respectively. We assume $V > 0$ and that the plug-in estimators satisfy $\hat{\Gamma} \xrightarrow{p} \Gamma$ and $\hat{V} \xrightarrow{p} V$. The solution for $\hat{b}$  is
\[
\hat{b} = \operatorname{sign}(\hat{\Gamma}) \cdot \max\left( 0, \frac{\,|\hat{\Gamma}| - \frac{1}{2} \lambda \hat{d}_a^2\,}{\hat{V}} \right),
\]
The limit of $\hat{b}$ is therefore determined by the behavior of the penalty term $\lambda \hat{d}_a^2$. Throughout this proof, $\lambda\to\infty$ and $\lambda/n\to0$ in probability.
\paragraph{When $d_a=0$.} Here the discrepancy is centered at zero, and $\hat{d}_a$ is  $\sqrt{n}$-consistent so that $\hat{d}_a = O_p(n^{-1/2})$ and $n\hat{d}_a^2 = O_p(1)$. Hence
\[
\lambda \hat{d}_a^2 = (\lambda/n)\,O_p(1) \xrightarrow{p} 0 .
\]
Since $\frac{1}{2}\lambda \hat{d}_a^2 \to 0$ in probability, the numerator of the soft-thresholding solution converges to $|\Gamma|$, and by the continuous mapping theorem
\[
\hat{b} \xrightarrow{p} \operatorname{sign}(\Gamma) \cdot \frac{|\Gamma|}{V} = \frac{\Gamma}{V}.
\]
When $\Gamma = 0$ both sides equal zero and the same limit holds. Thus $\hat b\xrightarrow{p}b^\star=\Gamma/V$ when $d_a=0$.
\paragraph{When $d_a\ne0$ is fixed.} Here $d^*=d_a$, so that $\hat{d}_a \xrightarrow{p} d^* \ne 0$, and hence $n\hat{d}_a^2 \xrightarrow{p} \infty$ at rate $n$, implying 
\[
\lambda \hat{d}_a^2 = \lambda\{(d^*)^2+o_p(1)\} \longrightarrow \infty ,
\]
while $|\hat\Gamma|=O_p(1)$. Consequently, $|\hat\Gamma|-\tfrac12\lambda\hat d_a^2<0$ with probability tending to one. The soft-thresholding formula then gives $P(\hat b=0)\to1$, and hence $\hat b\xrightarrow{p}0$.

\subsection*{Proof of Theorem 2}

Let $\phi_{Y,i}$, $\phi_{Z^1,i}$, $\phi_{Z^0,i}$ be mean-zero influence functions for $\hat{\psi}_{a,Y}$, $\hat{\psi}^1_{a,Z}$, $\hat{\psi}^0_{a,Z}$, respectively, and set $\phi_{d,i} = \phi_{Z^1,i} - \phi_{Z^0,i}$. Then
\[
\sqrt{n} \begin{pmatrix} \hat{\psi}_{a,Y} - \psi_{a,Y} \\ \hat{d}_a - d_a \end{pmatrix}
= \frac{1}{\sqrt{n}} \sum_{i=1}^n \begin{pmatrix} \phi_{Y,i} \\ \phi_{d,i} \end{pmatrix} + o_p(1).
\]
We take the two study samples to be independent, with independent and identically distributed observations within each study and $n_s/n\to p_s\in(0,1)$ for $s=0,1$. We use influence functions centered within study. In the following expressions, variances and covariances are taken under the mixture with study probabilities $p_0$ and $p_1$.

Define the second moments
\[
\sigma_{YY} = \mathrm{Var}(\phi_{Y,i}), \quad V = \mathrm{Var}(\phi_{d,i}), \quad \Gamma = \mathrm{Cov}(\phi_{Y,i}, \phi_{d,i}).
\]

First suppose $d_a=0$, so that $\hat{d}_a = O_p(n^{-1/2})$, and $\hat{b} \xrightarrow{p} \Gamma/V$ by Theorem 1. Then, noting $\hat{b}$ can be written as $\Gamma/V + (\hat{b} - \Gamma/V)$ we have that
\[
\sqrt{n}\left(\hat{\psi}_{a,CV} - \psi_{a,Y}\right)
= \sqrt{n}\left[(\hat{\psi}_{a,Y} - \psi_{a,Y}) - \tfrac{\Gamma}{V}\hat{d}_a\right] - \sqrt{n}\left(\hat{b} - \tfrac{\Gamma}{V}\right)\hat{d}_a .
\]
Noting $\hat{b} - \Gamma/V = o_p(1)$ and $\hat{d}_a = O_p(n^{-1/2})$, we have that $\sqrt{n}(\hat{b} - \Gamma/V)\hat{d}_a = n^{1/2} \cdot o_p(n^{-1/2}) = o_p(1)$. Substituting the influence function representations above then yields the first-order expansion
\[
\sqrt{n}\left(\hat{\psi}_{a,CV} - \psi_{a,Y}\right) = \frac{1}{\sqrt{n}} \sum_{i=1}^n \left[\phi_{Y,i} - \tfrac{\Gamma}{V} \phi_{d,i}\right] + o_p(1).
\]
By within-study centering, the limiting variance is the sum of the two within-study variances weighted by $p_s$. Equivalently, under the mixture defined above,
\[
\mathrm{Var}\left(\phi_{Y,i} - \tfrac{\Gamma}{V}\phi_{d,i}\right) = \sigma_{YY} - 2\tfrac{\Gamma}{V}\Gamma + \left(\tfrac{\Gamma}{V}\right)^2 V = \sigma_{YY} - \frac{\Gamma^2}{V}.
\]
Applying the central limit theorem within each study and using independence across studies, we have $\sqrt{n}(\hat{\psi}_{a,CV} - \psi_{a,Y}) \xrightarrow{d} N(0, \sigma_{YY} - \Gamma^2/V)$. Since $\Gamma^2/V \geq 0$, the asymptotic variance is less than or equal to $\sigma_{YY}$, confirming the efficiency gain from the control variate adjustment.

Now suppose $d_a=d^*\ne0$ is fixed. Then $\hat{d}_a \xrightarrow{p} d^* \neq 0$, and the proof of Theorem 1 shows that $\lambda \hat{d}_a^2 \xrightarrow{p} \infty$ while $|\hat{\Gamma}|$ is bounded in probability, so that $P(\hat{b} = 0) \to 1$. Writing
\[
\sqrt{n}\left(\hat{\psi}_{a,CV} - \psi_{a,Y}\right) = \sqrt{n}\left(\hat{\psi}_{a,Y} - \psi_{a,Y}\right) - \sqrt{n}\,\hat{b}\,\hat{d}_a ,
\]
the second term is zero with probability tending to one, and the estimator has the same limiting distribution as the target-only estimator, $\sqrt{n}(\hat{\psi}_{a,CV} - \psi_{a,Y}) \xrightarrow{d} N(0, \sigma_{YY})$.

\section{Penalized Estimator}
\label{app:derivation_b}

\subsection{Cross-Validation for Tuning Parameter Selection}
\label{app:cross_validation}
We use a $K$-fold cross-validation procedure, following the approach in \citep{han2025federated}, to select the tuning parameter $\lambda$.  Briefly, we partition the data from both the sources into $K$ equally sized disjoint folds. For each fold $k \in \{1, \dots, K\}$, the data in that fold is held out as a validation set, while the data from the remaining $K-1$ folds serve as a training set.

For each training set, the components of the penalized estimator---specifically the discrepancy $d$, the covariance $\Gamma$, and the variance $V$---are estimated using only the training data. For each candidate value of $\lambda$ in a pre-specified grid, a corresponding coefficient $\hat{b}(\lambda)$ is calculated using the penalized objective function. For each candidate $\lambda$, we compare the penalized estimate from the training folds with the target-only estimate in the held-out fold using the squared-error loss

\begin{equation}
Q_k(\lambda) =
\left(
\hat{\psi}_{CV,\text{train},k}(\lambda)
-
\hat{\psi}_{Y,\text{val},k}
\right)^2,
\end{equation}
where
\begin{equation}
\hat{\psi}_{CV,\text{train},k}(\lambda)
=
\hat{\psi}_{Y,\text{train},k}
-
\hat{b}_{\text{train},k}(\lambda)\,
\hat{d}_{\text{train},k}.
\end{equation}

We repeat the above process for all $K$ folds, selecting the final optimal tuning parameter $\lambda_{\text{opt}}$ as the value of $\lambda$ corresponding to the lowest average $Q$ loss across all $K$ folds.

\section{Additional Simulation Details}
\label{app:additional-simulation-details}

This section provides additional implementation details for the simulation studies described in Section~5. All simulations were conducted in R using a shared set of functions for data generation, nuisance-function estimation, and construction of the three estimators. Separate simulation scripts were then used for the fixed-grid and cross-validated tuning analyses.

For the single-secondary-outcome simulations, the study-membership coefficients were $(\alpha_{0,S},\alpha_{1,S})=(0.2,0.5)$, and the randomization probabilities were $p_{A1}=0.45$ in the target study and $p_{A0}=0.55$ in the source study. We set $(\beta_0,\beta_1,\beta_2,\beta_3)=(1,1,1,1)$ and $(\gamma_0,\gamma_1,\gamma_2)=(0.2,2,0.1)$. The independent Gaussian errors had variances $\sigma_Z^2=2.25$ and $\sigma_Y^2=0.09$. The main setting used $\gamma_3=0.5$, with $\gamma_3=0.25$ and $1$ in the additional cross-validated analyses.

\subsection{Nuisance-Function Estimation and Construction of the Estimators}

The same nuisance-function estimators were used in both the fixed-grid and cross-validated simulations. Although the data-generating mechanism depends on the five baseline covariates through their average $\bar X_i$, the fitted nuisance models included $X_{i1},\ldots,X_{i5}$ as separate predictors. Thus, the fitted models were not given prior knowledge that $\bar X_i$ was sufficient under the data-generating mechanism.

For each treatment level $a\in\{0,1\}$, the target-study primary-outcome regression $\mu^Y_a(\bX)=\E[Y\mid A=a,\bX,S=1]$ was estimated using linear regression among target-study individuals with $A=a$. The target-study treatment probability $\pi_a(\bX)=\mathbb{P}(A=a\mid \bX,S=1)$ was fixed at its known randomization value. These nuisance-function estimates were used to construct the AIPW estimator $\widehat\psi_{a,Y}$ and its estimated influence function. The target-study ATE estimator was then calculated as $\widehat\tau_Y=\widehat\psi_{1,Y}-\widehat\psi_{0,Y}$.

The target-study secondary-outcome regression $\mu^{Z,1}_a(\bX)=\E[Z\mid A=a,\bX,S=1]$ was estimated in the same way using linear regression among target-study individuals with $A=a$. Together with the known target-study randomization probability, this model was used to construct the target-study AIPW estimator $\widehat\psi^1_{a,Z}$.

For the transported secondary-outcome estimator, the source-study outcome regression $\mu^{Z,0}_a(\bX)=\E[Z\mid A=a,\bX,S=0]$ was estimated using linear regression among source-study individuals with $A=a$. The source-study treatment probability $g_a(\bX)=\mathbb{P}(A=a\mid \bX,S=0)$ was fixed at its known randomization value. The study-membership probability $\kappa(\bX)=\mathbb{P}(S=1\mid \bX)$ was estimated using logistic regression in the pooled source and target samples. These nuisance-function estimates were used to construct the transported estimator $\widehat\psi^0_{a,Z}$ and its estimated influence function. Estimated study-membership probabilities were truncated to the interval $[0.01,0.99]$.

For each treatment level, the difference between the target-based and transported secondary-outcome estimators was calculated as $\widehat d_a=\widehat\psi^1_{a,Z}-\widehat\psi^0_{a,Z}$. For the target-population ATE, the control variate discrepancy was

$$
\widehat d
=
\left(\widehat\psi^1_{1,Z}-\widehat\psi^1_{0,Z}\right)
-
\left(\widehat\psi^0_{1,Z}-\widehat\psi^0_{0,Z}\right).
$$

Let $\widehat\phi_Y$ denote the estimated influence function of $\widehat\psi_Y$, and let $\widehat\phi_d$ denote the estimated influence function of $\widehat d$. We estimated their covariance and the variance of $\widehat\phi_d$ as $\widehat\Gamma=\operatorname{Cov}(\widehat\phi_Y,\widehat\phi_d)$ and $\widehat V=\operatorname{Var}(\widehat\phi_d)$.

The fixed control variate coefficient was calculated as $\widehat b_{\mathrm{fixed}}=\widehat\Gamma/\widehat V$, giving the fixed control variate estimator $\widehat\psi_{\mathrm{fixed}}=\widehat\psi_Y-\widehat b_{\mathrm{fixed}}\widehat d$. For a specified penalty parameter $\lambda$, the adaptive coefficient was calculated as

$$
\widehat b
=
\operatorname{sign}(\widehat\Gamma)
\max\left(
0,
\frac{|\widehat\Gamma|-\lambda\widehat d^2/2}{\widehat V}
\right),
$$

and the adaptive control variate estimator was $\widehat\psi_{\mathrm{CV}}=\widehat\psi_Y-\widehat b\widehat d$. Estimated standard errors were obtained from the empirical variance of the corresponding estimated influence functions.

\subsection{Fixed-Grid Tuning Analysis}

The fixed-grid simulation was used to examine how the adaptive estimator behaves across prespecified values of the tuning-rate parameter $\nu$. Total sample sizes were $n\in\{100,250,500,1000,2000\}$, and we varied $\nu\in\{0.1,\allowbreak 0.2,\allowbreak 0.3,\allowbreak 0.4,\allowbreak 0.45\}$. For each simulated dataset, the penalty was calculated as $\lambda=10n_1^\nu$, where $n_1$ was the realized number of target-study observations.

\begin{figure}[h!]
    \centering
    \includegraphics[width=1\textwidth]{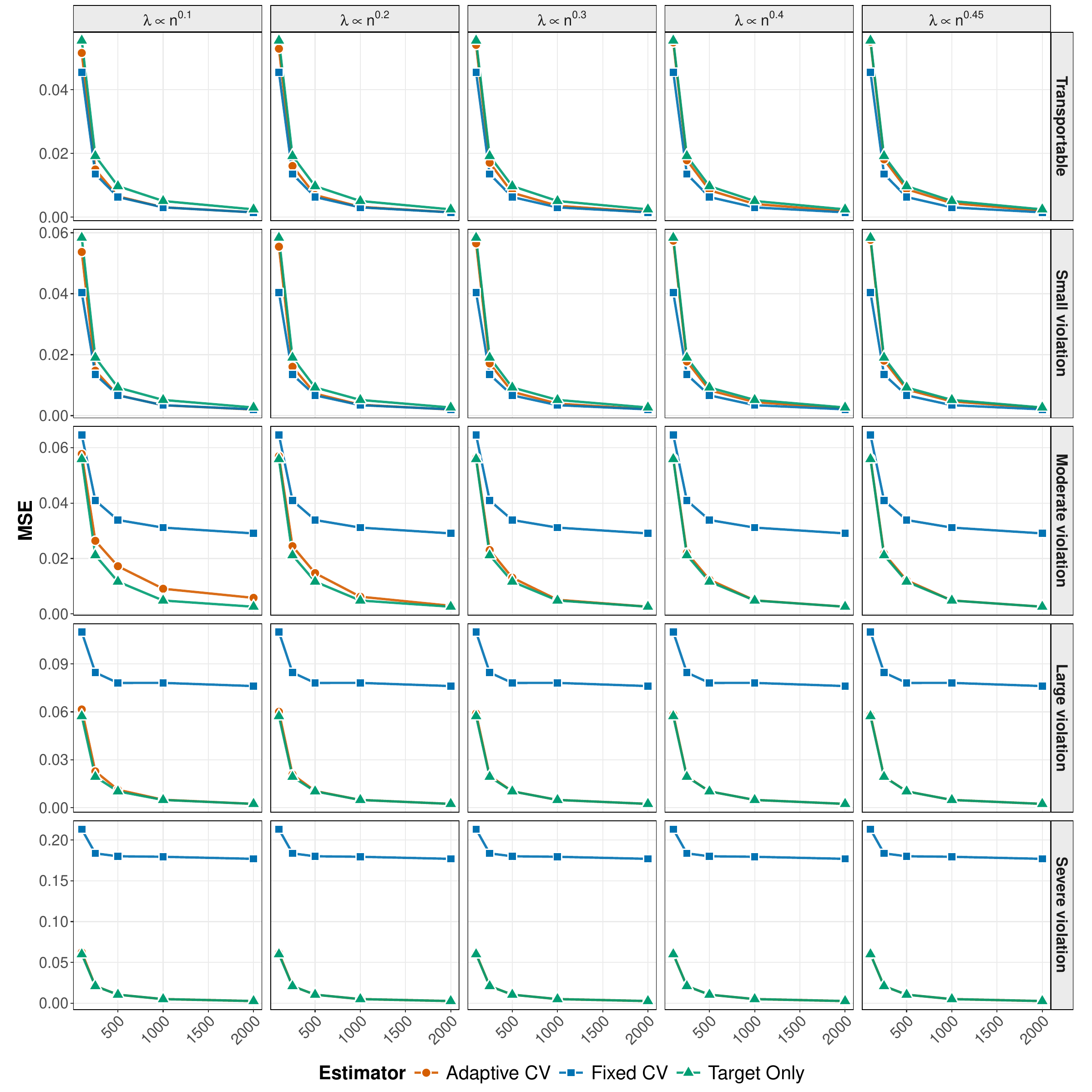}
    \caption{MSE under fixed tuning parameters, with $\gamma_3$ fixed at 0.5.}
    \label{fig:MSE_plot}
\end{figure}

The degree of violation of secondary-outcome transportability was controlled by $\delta$. The simulation script considered $\delta\in\{0,0.1,0.75,1.25,2\}$, with $\delta=0$ corresponding to transportability under the data-generating model. Positive values of $\delta$ introduced differences between the source and target studies in both the treatment main effect and the treatment-by-covariate interaction for the secondary outcome. Figure~\ref{fig:MSE_plot} shows these five scenarios.

For each combination of $n$, $\nu$, and $\delta$, $B=1000$ Monte Carlo datasets were generated. Within each replication, we calculated the target-only AIPW estimator, the fixed control variate estimator, and the adaptive control variate estimator. The true target-population ATE was approximated using a Monte Carlo sample of size $10^6$ by fixing treatment at $a=1$ and $a=0$ and calculating the difference between the resulting target-population mean outcomes.

For each estimator, mean squared error was calculated as

$$
\operatorname{MSE}(\widehat\tau)
=
\frac{1}{B}
\sum_{b=1}^{B}
\left(\widehat\tau_b-\tau\right)^2,
$$

where $\tau$ denotes the Monte Carlo approximation of the true target-population ATE. These results were used to construct Figure~\ref{fig:MSE_plot}, which compares MSE across sample sizes, values of $\nu$, and degrees of transportability violation.

Figure \ref{fig:MSE_plot} shows different MSE patterns depending on whether the secondary outcome is transportable across studies. In the transportable scenario ($\delta=0$), the fixed control variate estimator has the lowest MSE, since the control variate discrepancy is mean-zero and can reduce variance without introducing bias. Weaker penalties retained more of the unpenalized estimator's precision gain. At $n=500$, MSE relative to target-only was 0.65 for the unpenalized estimator, 0.67 for $\nu=0.1$, and 0.90 for $\nu=0.45$. Both control variate estimators also have lower MSE than the target-only estimator, agreeing with the variance reduction result in Theorem 2. When exchangeability is violated, the fixed control variate estimator has much larger MSE, and this increase becomes more clear as $\delta$ increases. This occurs because the control variate discrepancy is no longer mean-zero, so the fixed adjustment introduces bias. In contrast, the adaptive control variate estimator avoids this large MSE increase and stays close to the target-only estimator under stronger violations, which is consistent with Theorem~1 when the population discrepancy is nonzero, for which $\hat{b}$ converges to zero.

\subsection{Cross-Validated Tuning Analysis}

The cross-validated simulation was used to evaluate the data-adaptive estimator when the penalty parameter $\lambda$ was selected rather than fixed in advance. Candidate values consisted of 31 logarithmically spaced values between $0.01$ and $1000$, and five-fold cross-validation was performed separately within each simulated dataset.

For each fold, four of the five folds were used as the training sample. The nuisance functions, secondary-outcome discrepancy, influence-function covariance $\widehat\Gamma$, and influence-function variance $\widehat V$ were estimated using the training data. For each candidate value of $\lambda$, the corresponding adaptive coefficient $\widehat b_{\mathrm{train}}(\lambda)$ and control variate estimate were calculated using the training sample.

Candidate values of $\lambda$ were compared using the validation loss
\[
Q_k(\lambda)
=
\left(
\widehat\psi_{\mathrm{CV,train},k}(\lambda)
-
\widehat\psi_{Y,\mathrm{val},k}
\right)^2,
\]
where $\widehat\psi_{\mathrm{CV,train},k}(\lambda)$ is the penalized control variate estimate calculated from the training folds and $\widehat\psi_{Y,\mathrm{val},k}$ is the target-study-only AIPW estimate calculated in the held-out validation fold. Thus, the cross-validation procedure does not use the known true ATE from the simulation data-generating mechanism. The selected value of $\lambda$ minimized the average validation loss across the five folds. After selecting $\lambda$, the adaptive estimator was calculated using the full simulated dataset.

The cross-validated MSE and bias analyses each used $B=1000$ Monte Carlo replications for each combination of sample size and $\delta$. The true target-population ATE was used only after tuning to evaluate the simulation performance of the resulting estimators. The displayed results considered $\delta\in\{0,0.1,0.75,1.25,2\}$, representing increasing violations of secondary-outcome transportability.

\section{Extension: Multiple Secondary Outcomes}
\label{sec:multi-z}

We consider an extended setting where the researcher observes $\bm O_i = (Y_i, \bm Z_i,A_i,\bX_i, S_i)$, where $\bm Z_i = (Z_{1i},\ldots,Z_{Ki})$ now collects $K$ total secondary outcomes for unit $i$ that are measured in both studies. As in Section 2, the primary outcome $Y$ is only observed in the target study, where $S=1$. We continue to focus on the causal estimand $\E[Y(a)|S=1]=\theta_{a,Y}$, recalling $\tau = \theta_{1,Y}-\theta_{0,Y}$. 

We consider the earlier working exchangeability condition, assuming it holds for each $Z_k$, so that $\E[Z_k(a)\mid\bm X,S]=\E[Z_k(a)\mid\bm X]$. Write $\hat\mu^{Z_k}_a(x,s)$ for the estimated conditional mean of $Z_k$ given $A=a$, $\bm X=x$, and $S=s$, and $\hat\pi_a(x,s)$ for the estimated treatment probability in study $s$. The study 1 AIPW estimator for $\psi_{a,Y}$ is
\begin{equation*}
    \hat{\psi}_{a,Y} = \frac{1}{n_1} \sum_{i:S_i=1}
    \left[ \hat{\mu}^Y_a(\bm X_i) + \frac{1(A_i=a)}{\hat{\pi}_a(\bm X_i,1)} (Y_i - \hat{\mu}^Y_a(\bm X_i)) \right].
\end{equation*}
For secondary outcome $k$, the target-study and transported estimators are
\begin{align*}
    \hat{\psi}_{a,Z_k}^1
    &= \frac{1}{n_1}\sum_{i:S_i=1}\left[\hat\mu_a^{Z_k}(\bm X_i,1)
    +\frac{1(A_i=a)}{\hat\pi_a(\bm X_i,1)}
    \{Z_{ki}-\hat\mu_a^{Z_k}(\bm X_i,1)\}\right],\\
    \hat{\psi}_{a,Z_k}^0
    &= \frac{1}{n_1}\sum_{i:S_i=1}\hat\mu_a^{Z_k}(\bm X_i,0)\\
    &\quad +\frac{1}{n_1}\sum_{i:S_i=0}
    \frac{1(A_i=a)\hat\kappa(\bm X_i)}
    {\hat\pi_a(\bm X_i,0)\{1-\hat\kappa(\bm X_i)\}}
    \{Z_{ki}-\hat\mu_a^{Z_k}(\bm X_i,0)\}.
\end{align*}
Let $d_{a,k}=\psi^1_{a,Z_k}-\psi^0_{a,Z_k}$ denote the population discrepancy and $\hat d_{a,k}=\hat\psi^1_{a,Z_k}-\hat\psi^0_{a,Z_k}$ its estimate. Collecting the estimates in $\hat{\bm d}_a=(\hat d_{a,1},\ldots,\hat d_{a,K})^\top$, the unpenalized estimator, when $\hat V_a$ is nonsingular, is
\[
\hat \psi_a^\text{CV} = \hat \psi_{a,Y} - \hat \Gamma_a^\top \hat V_a^{-1} \hat{\bm d}_a,
\]
where $\Gamma_a=\operatorname{Cov}(\bm\phi_d,\phi_{a,Y})$ is a $K\times 1$ vector of covariances and $V_a=\operatorname{Var}(\bm\phi_d)$ is a $K\times K$ variance-covariance matrix. To construct a penalized adaptive control variates estimator, one can consider estimators in the class
\[
\hat \psi_a^\text{CV}(\bm b_a) = \hat \psi_{a,Y} - \bm b_a^\top \hat{\bm d}_a,
\]
Letting $\hat{\bm d}_a^2 = (\hat d_{a,1}^2,\ldots,\hat d_{a,K}^2)$, and assuming $\hat V_{a,kk}>0$ for each included outcome $k$, we minimize the penalized loss
\begin{align*}
\hat{\bm b}_a
&=
\underset{\bm b_a\in\mathbb R^K}{\arg\min}
\left\{
\bm b_a^\top\hat V_a\bm b_a
-
2\bm b_a^\top\hat\Gamma_a
+
\lambda
\sum_{k=1}^K
\frac{\hat d_{a,k}^2}{\sqrt{\hat V_{a,kk}}}
|b_{a,k}|
\right\}.
\end{align*}
The above loss is analogous to (3), where we normalize $\hat d_{a,k}^2$ to account for differences in scale of the $K$ secondary outcomes. For any tuning parameter $\lambda$, the above loss can be minimized through coordinate descent, and as in Section 4 one can obtain $\lambda$ through our proposed cross-validation procedure.

\subsection{Multiple Studies}

Although we have focused on a setting with a single source study, the proposed framework extends naturally to multiple source studies. Suppose there are $J$ source studies, indexed by $j=1,\ldots,J$. For each source study, let $\hat\psi_{a,Z}^{(j)}$ denote an estimator of the target-population secondary outcome mean obtained by transporting information from source study $j$. For each $j$, we can then construct 
\[
\hat d_{a,j}
=
\hat\psi_{a,Z}^{1}
-
\hat\psi_{a,Z}^{(j)},
\qquad j=1,\ldots,J,
\]
and collect these differences in
\[
\hat{\bm d}_a
=
(\hat d_{a,1},\ldots,\hat d_{a,J})^\top.
\]
The proposed control variate estimator and penalized loss can be applied using the same multi-secondary outcome methods proposed above.

Similarly, with both $J$ source studies and $K$ secondary outcomes, one can analogously define
\[
\hat d_{a,j,k}
=
\hat\psi_{a,Z_k}^{1}
-
\hat\psi_{a,Z_k}^{(j)}
\]
for each source--outcome pair $(j,k)$ and stack the resulting $J\cdot K$ differences.

\section{Additional Simulation Results}

\subsection*{Varying Strength of $Z-Y$ Relationship}

Recalling that $\gamma_3$ dictates the strength of the relationship between $Y$ and $Z$, we  additionally report results for $\gamma_3=0.25$ and $\gamma_3=1$. The main exercise reported in the manuscript considers $\gamma_3=0.5$.

\begin{figure}[h!]
    \centering
    \includegraphics[width=0.9\linewidth]{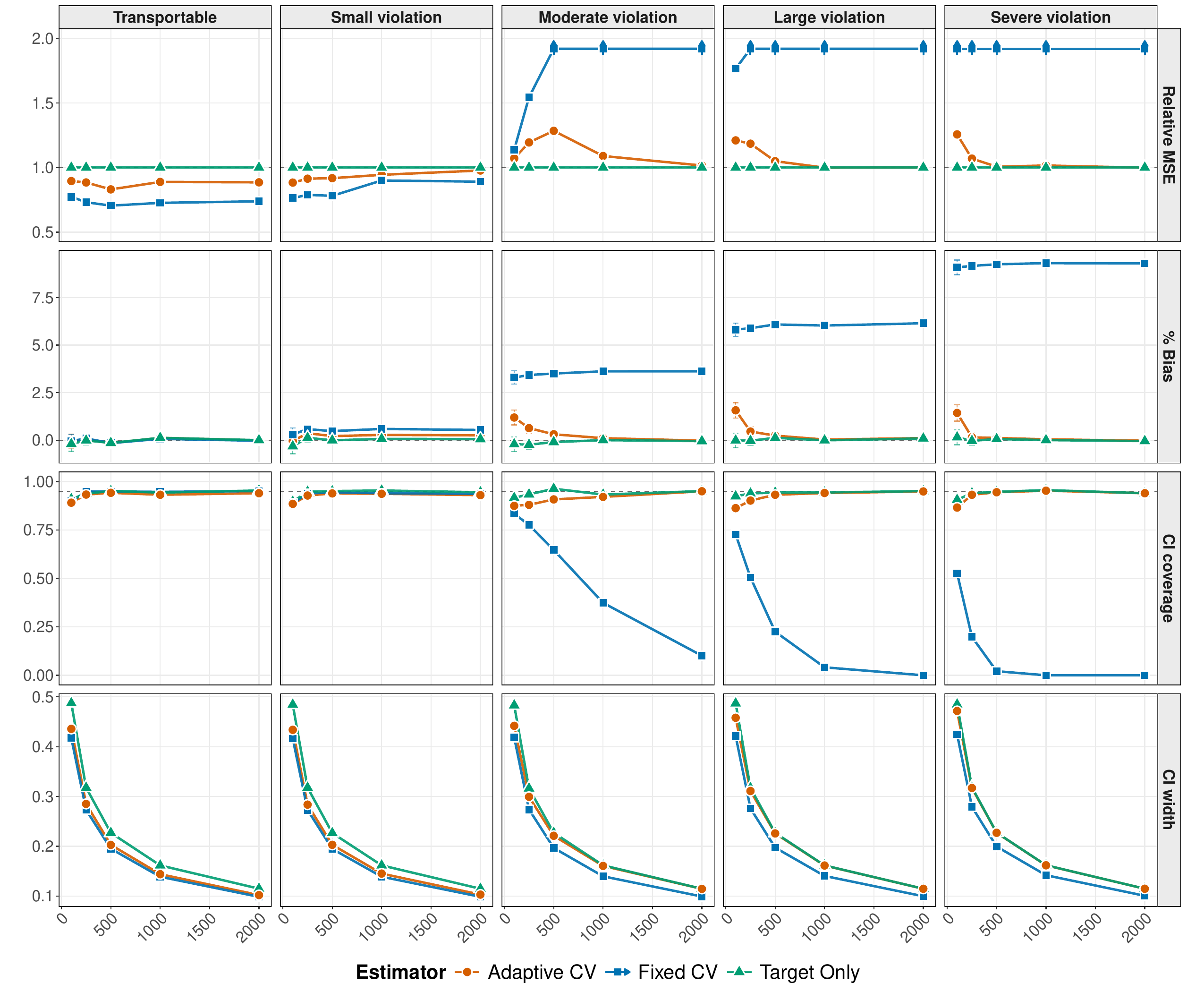}
    \caption{Main simulation exercise results with $\gamma_3=0.25$, corresponding to a weaker $Z-Y$ relationship relative to our baseline results.}
\end{figure}

\begin{figure}[h!]
    \centering
    \includegraphics[width=0.9\linewidth]{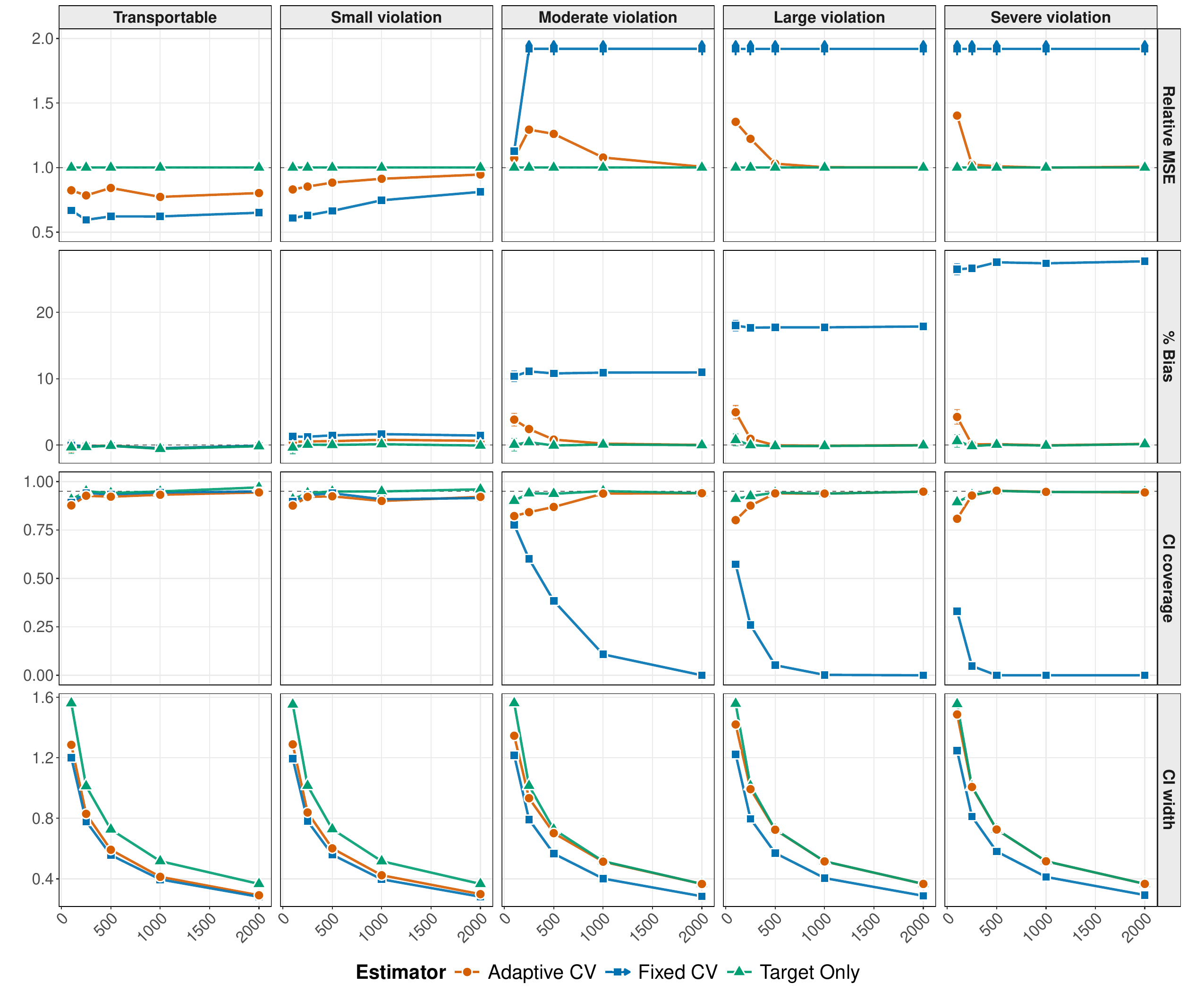}
    \caption{Main simulation exercise results with $\gamma_3=1$, corresponding to a stronger $Z-Y$ relationship relative to our baseline results.}
\end{figure}
\clearpage
\subsection*{Multiple Secondary Outcomes}

We investigate the performance of our proposed methods in settings where one has access to multiple secondary outcomes, using the multivariate extension to the adaptive estimator outlined in Section \ref{sec:multi-z}. 

The data-generating process is analogous to the one used in the main simulation exercise in Section 5. Here, for $k \in \{1,2\}$ we generate secondary outcomes according to 
\[
Z_{ki}=\beta_{0k}+\beta_{1k}A_i+\beta_{2k} \bar X_i+\beta_{3k}A_i \bar X_i+ (1-S)\delta_k\cdot (A_i + A_i \bar X_i) + \epsilon_{Z_k,i},
\] 
where 
\[
\bm \varepsilon_{Z,i} \sim N\left\{\bm 0, \ 1.5^2\begin{pmatrix}
    1 & 0.4\\[-.5em]
    0.4 & 1
\end{pmatrix}\right\}
\]
and we set $\bm \beta_0 = (1,-1)$, $\bm \beta_1=(1,0.5)$, $\bm \beta_2=(1,-0.5)$, $\bm \beta_3=\bm (1,0.5)$. The primary outcome is generated according to 
\[
Y_i = 0.2 + 2\cdot A_i + 0.1 \bar X_i + \gamma_3 \bm w^\top \bm Z_i + \varepsilon_{Y,i},
\]
where $\bm w = \bm \beta_1/\sqrt{\bm \beta_1^\top R\bm \beta_1}$, where $R$ is the secondary-error correlation matrix. Thus varying $\gamma_3 \in \{0.25,0.5,1\}$ continues to correspond to partial $R^2$ values of 61\%, 86.2\% and 96.2\%, respectively.

We used 100 Monte Carlo replications per scenario at each $n\in\{100,250,500,1000,2000\}$. As in our main exercise, $\delta_k$ dictates the degree to which Assumption 4 is violated. Fixing $\gamma_3=0.5$, we consider four scenarios for $\bm \delta$: (i) $\bm \delta = (0,0)$, (ii) $\bm \delta = (0.75,0)$, (iii) $\bm \delta = (0,0.75)$, and (iv) $\bm \delta = (0.75,0.75)$. These settings correspond to transportability holding for both secondary outcomes, $Z_2$ only, $Z_1$ only, and neither secondary outcome, respectively.

\begin{figure}
    \centering
    \includegraphics[width=\linewidth]{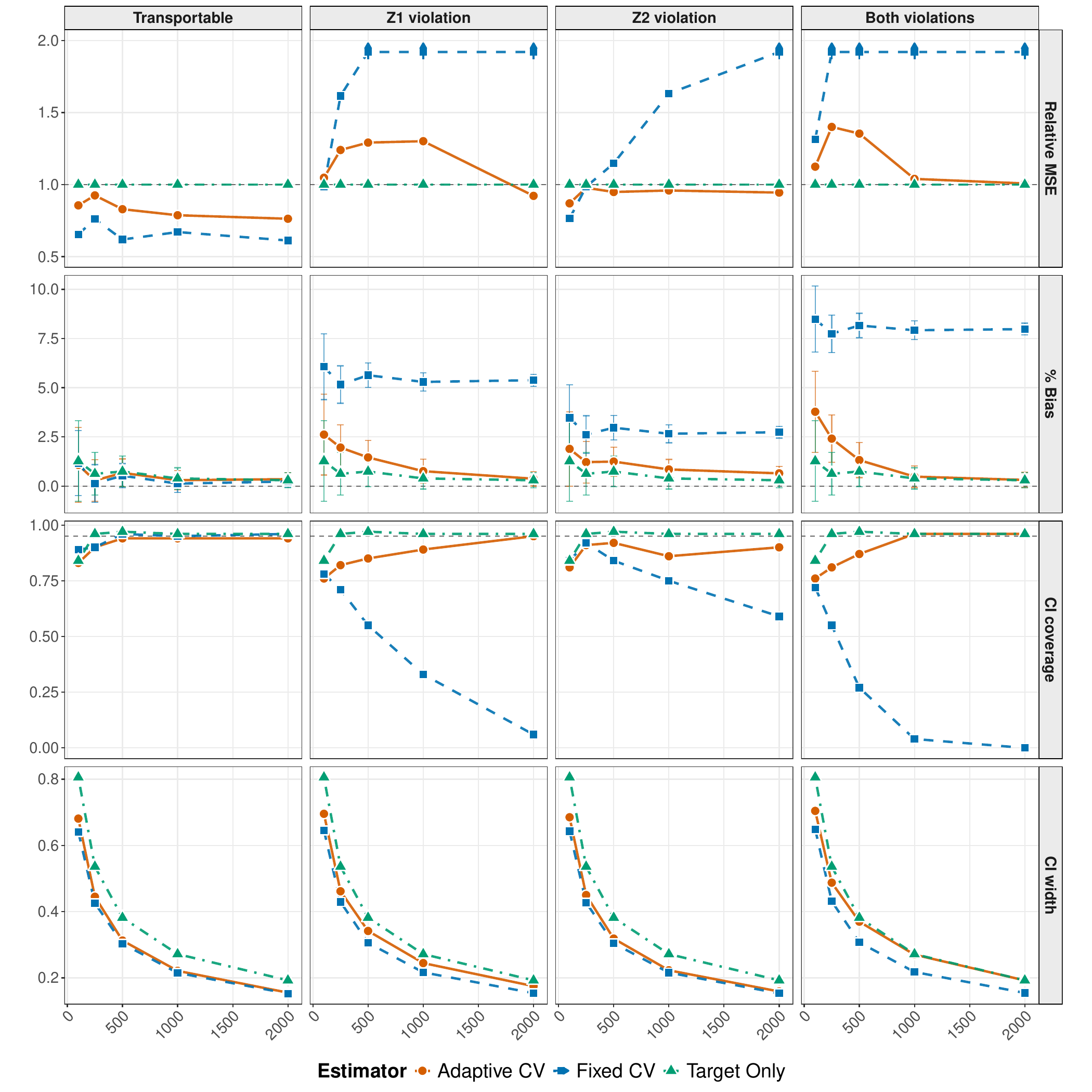}
    \caption{Results when varying $\delta_1$ and $\delta_2$, setting $\delta_k=0.75$ for violation scenarios and $\delta_k=0$ otherwise.}
    \label{fig:placeholder}
\end{figure}

\clearpage
\section{Trial analysis details}
In CASA, we used the first eight depression items to match the PHQ-8 used in ADAPT. At each visit (baseline and six months), we scored a questionnaire if the participant had answered at least 75 percent of the items. We filled in any remaining items with that participant's mean response on the completed items and summed the responses. Otherwise, we treated the score as missing. We calculated change as the six-month score minus the baseline score and included only participants with change scores for both PHQ-8 and GAD-7.

In all four comparisons, we adjusted for age, race (White versus non-White), marital status, history of depression, smoking history, body mass index, hypertension, diabetes mellitus, myocardial infarction, percutaneous coronary intervention, coronary artery bypass grafting, atrial fibrillation, and chronic obstructive pulmonary disease. We omitted sex and Hispanic ethnicity from the adjustment set, since ADAPT-HF included only three women and six Hispanic participants, resulting in too few observations to estimate these corresponding treatment interactions reliably.

Recalling that we use multiple imputation to address missing baseline covariates, for each study, we generated twenty completed datasets for the target analysis and twenty for the auxiliary analysis. Both imputation models included the adjustment covariates, treatment assignment, and the baseline and change scores for PHQ-8 and GAD-7. The target model also included the primary outcome and its baseline score. We assumed that baseline covariates were missing at random given the variables in each imputation model.

For the estimators in Section~3.1, we fit linear outcome regressions with separate intercepts and slopes by treatment arm. In the target study, we regressed the primary outcome on the adjustment covariates and the baseline primary outcome score. For each secondary outcome, we fit a regression in each study using the same covariates and that outcome's baseline score. We used predictions from the auxiliary study regressions to transport the secondary outcome effects. We used logistic regression with the adjustment covariates to estimate treatment probabilities within each study and study-membership probabilities in the pooled sample. We truncated both sets of probabilities to the interval $[0.01, 0.99]$ to limit extreme weights.

We used the multivariate control variate in Section~\ref{sec:multi-z}. Its two components were the differences between the target-study and transported effect estimates for PHQ-8 and GAD-7, respectively. The fixed estimator adjusted the target-only estimate using the unpenalized variance-minimizing coefficients. The adaptive estimator used the same two components and penalized the adjustment according to the observed discrepancies.

\end{document}